\PassOptionsToPackage{unicode}{hyperref}
\PassOptionsToPackage{hyphens}{url}
\PassOptionsToPackage{dvipsnames,svgnames,x11names}{xcolor}
\documentclass[
]{article}
\usepackage{amsmath,amssymb}
\usepackage{lmodern}
\usepackage{iftex}
\ifPDFTeX
  \usepackage[T1]{fontenc}
  \usepackage[utf8]{inputenc}
  \usepackage{textcomp} %
\else %
  \usepackage{unicode-math}
  \defaultfontfeatures{Scale=MatchLowercase}
  \defaultfontfeatures[\rmfamily]{Ligatures=TeX,Scale=1}
\fi
\IfFileExists{upquote.sty}{\usepackage{upquote}}{}
\IfFileExists{microtype.sty}{%
  \usepackage[]{microtype}
  \UseMicrotypeSet[protrusion]{basicmath} %
}{}
\makeatletter
\@ifundefined{KOMAClassName}{%
  \IfFileExists{parskip.sty}{%
    \usepackage{parskip}
  }{%
    \setlength{\parindent}{0pt}
    \setlength{\parskip}{6pt plus 2pt minus 1pt}}
}{%
  \KOMAoptions{parskip=half}}
\makeatother
\usepackage{xcolor}
\usepackage{graphicx}
\makeatletter
\providecommand*\pandocbounded[1]{%
  \begingroup
  \sbox0{#1}%
  \Gscale@div\@tempa{\textheight}{\dimexpr\ht0+\dp0\relax}%
  \Gscale@div\@tempb{\linewidth}{\wd0}%
  \ifdim\@tempb\p@<\@tempa\p@\let\@tempa\@tempb\fi
  \ifdim\@tempa\p@<\p@\scalebox{\@tempa}{\usebox0}\else\usebox{0}\fi
  \endgroup}
\makeatother
\makeatletter
\def\maxwidth{\ifdim\Gin@nat@width>\linewidth\linewidth\else\Gin@nat@width\fi}
\def\maxheight{\ifdim\Gin@nat@height>\textheight\textheight\else\Gin@nat@height\fi}
\makeatother
\setkeys{Gin}{width=\maxwidth,height=\maxheight,keepaspectratio}
\makeatletter
\def\fps@figure{htbp}
\makeatother
\providecommand{\tightlist}{%
  \setlength{\itemsep}{0pt}\setlength{\parskip}{0pt}}
\NewDocumentCommand\citeproctext{}{}
\NewDocumentCommand\citeproc{mm}{%
  \begingroup\def\citeproctext{#2}\cite{#1}\endgroup}
\makeatletter
 \let\@cite@ofmt\@firstofone
 \def\@biblabel#1{}
 \def\@cite#1#2{{#1\if@tempswa , #2\fi}}
\makeatother
\newlength{\cslhangindent}
\newlength{\csllabelwidth}
\newenvironment{CSLReferences}[2] %
 {\begin{list}{}{%
  \setlength{\itemindent}{0pt}
  \setlength{\leftmargin}{0pt}
  \setlength{\parsep}{0pt}
  \ifodd #1
   \setlength{\leftmargin}{\cslhangindent}
   \setlength{\itemindent}{-1\cslhangindent}
  \fi
  \setlength{\itemsep}{#2\baselineskip}}}
 {\end{list}}
\usepackage{calc}

\ifLuaTeX
\usepackage[bidi=basic]{babel}
\else
\usepackage[bidi=default]{babel}
\fi
\babelprovide[main,import]{american}

\def\languageshorthands#1{}
\ifLuaTeX
  \usepackage{selnolig}  %
\fi
\IfFileExists{bookmark.sty}{\usepackage{bookmark}}{\usepackage{hyperref}}
\IfFileExists{xurl.sty}{\usepackage{xurl}}{} %
\hypersetup{
  pdftitle={gwmock: A composable Python ecosystem for gravitational-wave
mock data challenges},
  pdfauthor={Isaac C. F. Wong, Francesco Cireddu, Robin Chan, Hanna
Stróżyk, Justin Janquart},
  pdflang={en-US},
  colorlinks=true,
  linkcolor={Maroon},
  filecolor={Maroon},
  citecolor={Blue},
  urlcolor={Blue},
  pdfcreator={LaTeX via pandoc}}

\title{gwmock: A composable Python ecosystem for gravitational-wave mock
data challenges}

\definecolor{c53baa1}{RGB}{83,186,161}
\definecolor{c202826}{RGB}{32,40,38}
\def \rorglobalscale {0.1}
\newcommand{\rorlogo}{%
\begin{tikzpicture}[y=1cm, x=1cm, yscale=\rorglobalscale,xscale=\rorglobalscale, every node/.append style={scale=\rorglobalscale}, inner sep=0pt, outer sep=0pt]
  \begin{scope}[even odd rule,line join=round,miter limit=2.0,shift={(-0.025, 0.0216)}]
    \path[fill=c53baa1,nonzero rule,line join=round,miter limit=2.0] (1.8164, 3.012) -- (1.4954, 2.5204) -- (1.1742, 3.012) -- (1.8164, 3.012) -- cycle;
    \path[fill=c53baa1,nonzero rule,line join=round,miter limit=2.0] (3.1594, 3.012) -- (2.8385, 2.5204) -- (2.5172, 3.012) -- (3.1594, 3.012) -- cycle;
    \path[fill=c53baa1,nonzero rule,line join=round,miter limit=2.0] (1.1742, 0.0669) -- (1.4954, 0.5588) -- (1.8164, 0.0669) -- (1.1742, 0.0669) -- cycle;
    \path[fill=c53baa1,nonzero rule,line join=round,miter limit=2.0] (2.5172, 0.0669) -- (2.8385, 0.5588) -- (3.1594, 0.0669) -- (2.5172, 0.0669) -- cycle;
    \path[fill=c202826,nonzero rule,line join=round,miter limit=2.0] (3.8505, 1.4364).. controls (3.9643, 1.4576) and (4.0508, 1.5081) .. (4.1098, 1.5878).. controls (4.169, 1.6674) and (4.1984, 1.7642) .. (4.1984, 1.8777).. controls (4.1984, 1.9719) and (4.182, 2.0503) .. (4.1495, 2.1132).. controls (4.1169, 2.1762) and (4.0727, 2.2262) .. (4.0174, 2.2635).. controls (3.9621, 2.3006) and (3.8976, 2.3273) .. (3.824, 2.3432).. controls (3.7505, 2.359) and (3.6727, 2.367) .. (3.5909, 2.367) -- (2.9676, 2.367) -- (2.9676, 1.8688).. controls (2.9625, 1.8833) and (2.9572, 1.8976) .. (2.9514, 1.9119).. controls (2.9083, 2.0164) and (2.848, 2.1056) .. (2.7705, 2.1791).. controls (2.6929, 2.2527) and (2.6014, 2.3093) .. (2.495, 2.3487).. controls (2.3889, 2.3881) and (2.2728, 2.408) .. (2.1468, 2.408).. controls (2.0209, 2.408) and (1.905, 2.3881) .. (1.7986, 2.3487).. controls (1.6925, 2.3093) and (1.6007, 2.2527) .. (1.5232, 2.1791).. controls (1.4539, 2.1132) and (1.3983, 2.0346) .. (1.3565, 1.9436).. controls (1.3504, 2.009) and (1.3351, 2.0656) .. (1.3105, 2.1132).. controls (1.2779, 2.1762) and (1.2338, 2.2262) .. (1.1785, 2.2635).. controls (1.1232, 2.3006) and (1.0586, 2.3273) .. (0.985, 2.3432).. controls (0.9115, 2.359) and (0.8337, 2.367) .. (0.7519, 2.367) -- (0.1289, 2.367) -- (0.1289, 0.7562) -- (0.4837, 0.7562) -- (0.4837, 1.4002) -- (0.6588, 1.4002) -- (0.9956, 0.7562) -- (1.4211, 0.7562) -- (1.0118, 1.4364).. controls (1.1255, 1.4576) and (1.2121, 1.5081) .. (1.2711, 1.5878).. controls (1.2737, 1.5915) and (1.2761, 1.5954) .. (1.2787, 1.5991).. controls (1.2782, 1.5867) and (1.2779, 1.5743) .. (1.2779, 1.5616).. controls (1.2779, 1.4327) and (1.2996, 1.3158) .. (1.3428, 1.2113).. controls (1.3859, 1.1068) and (1.4462, 1.0176) .. (1.5237, 0.944).. controls (1.601, 0.8705) and (1.6928, 0.8139) .. (1.7992, 0.7744).. controls (1.9053, 0.735) and (2.0214, 0.7152) .. (2.1474, 0.7152).. controls (2.2733, 0.7152) and (2.3892, 0.735) .. (2.4956, 0.7744).. controls (2.6016, 0.8139) and (2.6935, 0.8705) .. (2.771, 0.944).. controls (2.8482, 1.0176) and (2.9086, 1.1068) .. (2.952, 1.2113).. controls (2.9578, 1.2253) and (2.9631, 1.2398) .. (2.9681, 1.2544) -- (2.9681, 0.7562) -- (3.3229, 0.7562) -- (3.3229, 1.4002) -- (3.4981, 1.4002) -- (3.8349, 0.7562) -- (4.2603, 0.7562) -- (3.8505, 1.4364) -- cycle(0.9628, 1.7777).. controls (0.9438, 1.7534) and (0.92, 1.7357) .. (0.8911, 1.7243).. controls (0.8623, 1.7129) and (0.83, 1.706) .. (0.7945, 1.7039).. controls (0.7588, 1.7015) and (0.7252, 1.7005) .. (0.6932, 1.7005) -- (0.4839, 1.7005) -- (0.4839, 2.0667) -- (0.716, 2.0667).. controls (0.7477, 2.0667) and (0.7805, 2.0643) .. (0.8139, 2.0598).. controls (0.8472, 2.0553) and (0.8768, 2.0466) .. (0.9025, 2.0336).. controls (0.9282, 2.0206) and (0.9496, 2.0021) .. (0.9663, 1.9778).. controls (0.9829, 1.9534) and (0.9914, 1.9209) .. (0.9914, 1.8799).. controls (0.9914, 1.8362) and (0.9819, 1.8021) .. (0.9628, 1.7777) -- cycle(2.6125, 1.3533).. controls (2.5889, 1.2904) and (2.5553, 1.2359) .. (2.5112, 1.1896).. controls (2.4672, 1.1433) and (2.4146, 1.1073) .. (2.3529, 1.0814).. controls (2.2916, 1.0554) and (2.2228, 1.0427) .. (2.1471, 1.0427).. controls (2.0712, 1.0427) and (2.0026, 1.0557) .. (1.9412, 1.0814).. controls (1.8799, 1.107) and (1.8272, 1.1433) .. (1.783, 1.1896).. controls (1.7391, 1.2359) and (1.7052, 1.2904) .. (1.6817, 1.3533).. controls (1.6581, 1.4163) and (1.6465, 1.4856) .. (1.6465, 1.5616).. controls (1.6465, 1.6359) and (1.6581, 1.705) .. (1.6817, 1.7687).. controls (1.7052, 1.8325) and (1.7388, 1.8873) .. (1.783, 1.9336).. controls (1.8269, 1.9799) and (1.8796, 2.0159) .. (1.9412, 2.0418).. controls (2.0026, 2.0675) and (2.0712, 2.0804) .. (2.1471, 2.0804).. controls (2.223, 2.0804) and (2.2916, 2.0675) .. (2.3529, 2.0418).. controls (2.4143, 2.0161) and (2.467, 1.9799) .. (2.5112, 1.9336).. controls (2.5551, 1.8873) and (2.5889, 1.8322) .. (2.6125, 1.7687).. controls (2.636, 1.705) and (2.6477, 1.6359) .. (2.6477, 1.5616).. controls (2.6477, 1.4856) and (2.636, 1.4163) .. (2.6125, 1.3533) -- cycle(3.8015, 1.7777).. controls (3.7825, 1.7534) and (3.7587, 1.7357) .. (3.7298, 1.7243).. controls (3.701, 1.7129) and (3.6687, 1.706) .. (3.6333, 1.7039).. controls (3.5975, 1.7015) and (3.5639, 1.7005) .. (3.5319, 1.7005) -- (3.3226, 1.7005) -- (3.3226, 2.0667) -- (3.5547, 2.0667).. controls (3.5864, 2.0667) and (3.6192, 2.0643) .. (3.6526, 2.0598).. controls (3.6859, 2.0553) and (3.7155, 2.0466) .. (3.7412, 2.0336).. controls (3.7669, 2.0206) and (3.7883, 2.0021) .. (3.805, 1.9778).. controls (3.8216, 1.9534) and (3.8301, 1.9209) .. (3.8301, 1.8799).. controls (3.8301, 1.8362) and (3.8206, 1.8021) .. (3.8015, 1.7777) -- cycle;
  \end{scope}
\end{tikzpicture}
}

\usepackage[affil-it]{authblk}
\usepackage{orcidlink}
\author[1,3%
  \ensuremath\mathparagraph]{Isaac C. F. Wong%
    \,\orcidlink{0000-0003-2166-0027}\,%
    }
\author[2,3%
  ]{Francesco Cireddu%
    \,\orcidlink{0009-0002-7074-4278}\,%
    }
\author[4,5%
  ]{Robin Chan%
    \,\orcidlink{0009-0004-1594-7501}\,%
    }
\author[6%
  ]{Hanna Stróżyk%
    \,\orcidlink{0009-0006-5803-1119}\,%
    }
\author[4,7%
  ]{Justin Janquart%
    \,\orcidlink{0000-0003-2888-7152}\,%
    }

\affil[1]{KU Leuven, Department of Electrical Engineering (ESAT),
STADIUS Center for Dynamical Systems, Signal Processing and Data
Analytics, B-3001 Leuven, Belgium%
    \,\protect\href{https://ror.org/05f950310}{\protect\rorlogo}\,%
  }
\affil[2]{Department of Physics and Astronomy, Laboratory for
Semiconductor Physics, KU Leuven, B-3001 Leuven, Belgium%
    \,\protect\href{https://ror.org/05f950310}{\protect\rorlogo}\,%
  }
\affil[3]{Leuven Gravity Institute, KU Leuven, Celestijnenlaan 200D box
2415, 3001 Leuven, Belgium%
    \,\protect\href{https://ror.org/05f950310}{\protect\rorlogo}\,%
  }
\affil[4]{Royal Observatory of Belgium, Avenue Circulaire, 3, 1180
Uccle, Belgium%
    \,\protect\href{https://ror.org/00hjks330}{\protect\rorlogo}\,%
  }
\affil[5]{Department of Physics \& Astronomy, Ghent University,
Proeftuinstraat 86, 9000 Ghent, Belgium%
    \,\protect\href{https://ror.org/00cv9y106}{\protect\rorlogo}\,%
  }
\affil[6]{University of Warsaw, Faculty of Physics, Pasteura 5, 02-093
Warsaw, Poland%
    \,\protect\href{https://ror.org/039bjqg32}{\protect\rorlogo}\,%
  }
\affil[7]{Centre for Cosmology, Particle Physics and Phenomenology -
CP3, Université Catholique de Louvain, Louvain-La-Neuve, B-1348,
Belgium%
    \,\protect\href{https://ror.org/2.495e992}{\protect\rorlogo}\,%
  }
\affil[$\mathparagraph$]{Corresponding author: \href{mailto:chunfung.wong@kuleuven.be}{chunfung.wong@kuleuven.be}}
\date{1 December 2026}

\begin{document}
\maketitle

\section{Summary}\label{summary}

Gravitational-wave (GW) observatories validate their analysis software
on \emph{mock data challenges} (MDCs): synthetic detector data
containing a known population of injected signals, used to test
detection and inference pipelines before they are applied to real
observations. Building an MDC requires three ingredients that are
usually maintained by separate tools --- a population of astrophysical
sources, the detector-frame signals those sources produce, and the
instrumental noise they are embedded in --- assembled reproducibly
across a detector network.

\texttt{gwmock} is an open-source Python ecosystem that makes this
assembly modular and reproducible. It is not tied to one detector or one
data challenge. The current release simulates networks of ground-based
detectors, including next-generation observatories such as the Einstein
Telescope (\citeproc{ref-2503.12263}{ET Collaboration, 2026};
\citeproc{ref-1912.02622}{Maggiore et al., 2020};
\citeproc{ref-10.1088ux2f0264-9381ux2f27ux2f19ux2f194002}{Punturo et
al., 2010}), where catalogue-scale, multi-detector simulation is a
routine requirement; support for space-based detectors such as the Laser
Interferometer Space Antenna (LISA) is planned. The ecosystem consists
of six packages (\autoref{fig:architecture}). \texttt{gwmock-pop}
supplies the source population: it draws from published catalogues,
loads user files or Zenodo records, converts population-synthesis
output, or samples source parameters from user-specified probability
distributions. \texttt{gwmock-signal} turns compact-binary, burst,
continuous-wave, and stochastic-background sources into the strain each
detector records, through interchangeable waveform backends, one of
which generates many events at once on a graphics processing unit (GPU;
see Software design). \texttt{gwmock-noise} synthesises colored,
correlated instrumental noise with spectral lines and detector glitches.
\texttt{gwmock} orchestrates these three stages into complete MDC
datasets, driven by a single YAML configuration and written as HDF5
files or as frame files in GWF, the frame format that gravitational-wave
observatories use to store detector data. \texttt{gwmock-data} is the
shared data layer that \texttt{gwmock} and the three stage packages
depend on: the time-series and multi-detector strain types that carry
strain data, and their HDF5 input and output. \texttt{gwmock-benchmark}
is not part of the generation chain but checks it: it tracks how closely
the accelerated backends agree with established reference codes, and how
fast they run across hardware.

\section{Statement of need}\label{statement-of-need}

Preparing for next-generation detectors means simulating far more data,
and far more often, than current pipelines were designed for. The
Einstein Telescope is expected to observe \(\mathcal{O}(10^5)\)
compact-binary coalescences per year (\citeproc{ref-2503.12263}{ET
Collaboration, 2026}), so MDCs must scale from a handful of injections
to full catalogues, span a network of detectors, and be regenerated
whenever priors, waveform models, or detector configurations change. In
practice researchers stitch this together from general-purpose libraries
with bespoke scripts, which makes simulation campaigns hard to reproduce
and slow to iterate.

The community already has mature components: \texttt{LALSuite}
(\citeproc{ref-lalsuite}{LIGO Scientific Collaboration, Virgo
Collaboration and KAGRA Collaboration, 2018}), the reference library for
waveforms and detector data analysis; \texttt{PyCBC}
(\citeproc{ref-1508.02357}{Usman et al., 2016}), a toolkit for
compact-binary searches, parameter estimation, data handling, and signal
injection; \texttt{bilby} (\citeproc{ref-1811.02042}{Ashton et al.,
2019}) for Bayesian inference; \texttt{gwpopulation}
(\citeproc{ref-2409.14143}{Talbot et al., 2025}) for inferring
population properties from observed events; and \texttt{GWpy}
(\citeproc{ref-10.1016ux2fj.softx.2021.100657}{Macleod et al., 2021})
for detector data handling. What has been missing is a thin,
reproducible forward layer that composes these pieces specifically for
MDC generation: one that keeps population, signal, and noise as
independently swappable stages, exposes a single configuration surface,
records rich, serialisable metadata that ties each catalogue to its
configuration and software provenance, and can exploit modern
accelerators for catalogue-scale runs without locking users into a
single waveform implementation. \texttt{gwmock} fills that gap with a
configuration-driven orchestrator that produces detector-frame datasets
for whole networks, a task the inference-oriented stack does not cover,
while remaining open to third-party population, signal, and noise
backends through public protocols. Its users are GW data analysts and
pipeline developers who need reproducible, network-wide, catalogue-scale
synthetic data with traceable provenance, such as those preparing the
Einstein Telescope MDCs.

\section{State of the field}\label{state-of-the-field}

\texttt{gwmock-signal} does not reimplement waveform physics; it wraps
existing generators --- \texttt{LALSuite} (the default and production
reference) (\citeproc{ref-lalsuite}{LIGO Scientific Collaboration, Virgo
Collaboration and KAGRA Collaboration, 2018}), \texttt{PyCBC}
(\citeproc{ref-1508.02357}{Usman et al., 2016}), and \texttt{ripple}
(\citeproc{ref-2302.05329}{Edwards et al., 2024}) --- behind one stable
interface, and adds a GPU-batched assembly path for on-device,
catalogue-scale generation when \texttt{ripple}'s JAX waveforms are
selected. This complements those libraries rather than competing with
them: the value added is the uniform interface and that JAX-only batched
path, validated against the \texttt{LALSuite} reference.

\texttt{gwmock-pop} is, by design, the forward counterpart to
\texttt{gwpopulation} (\citeproc{ref-2409.14143}{Talbot et al., 2025}):
where \texttt{gwpopulation} infers population hyper-parameters from
observed events, \texttt{gwmock-pop} provides the source catalogue an
MDC injects. It draws from published population catalogues, loads
user-supplied catalogues from local files or Zenodo records, and
converts population-synthesis output into catalogues; it can also draw
synthetic catalogues from configurable priors through a graph-driven
sampler that lets users declare arbitrary parameter-dependency
structures in YAML/TOML, with presets reflecting recent observed
populations (\citeproc{ref-2508.18083}{LIGO Scientific Collaboration,
Virgo Collaboration and KAGRA Collaboration, 2026}).

\section{Software design}\label{software-design}

\begin{figure}
\centering
\pandocbounded{\includegraphics[keepaspectratio]{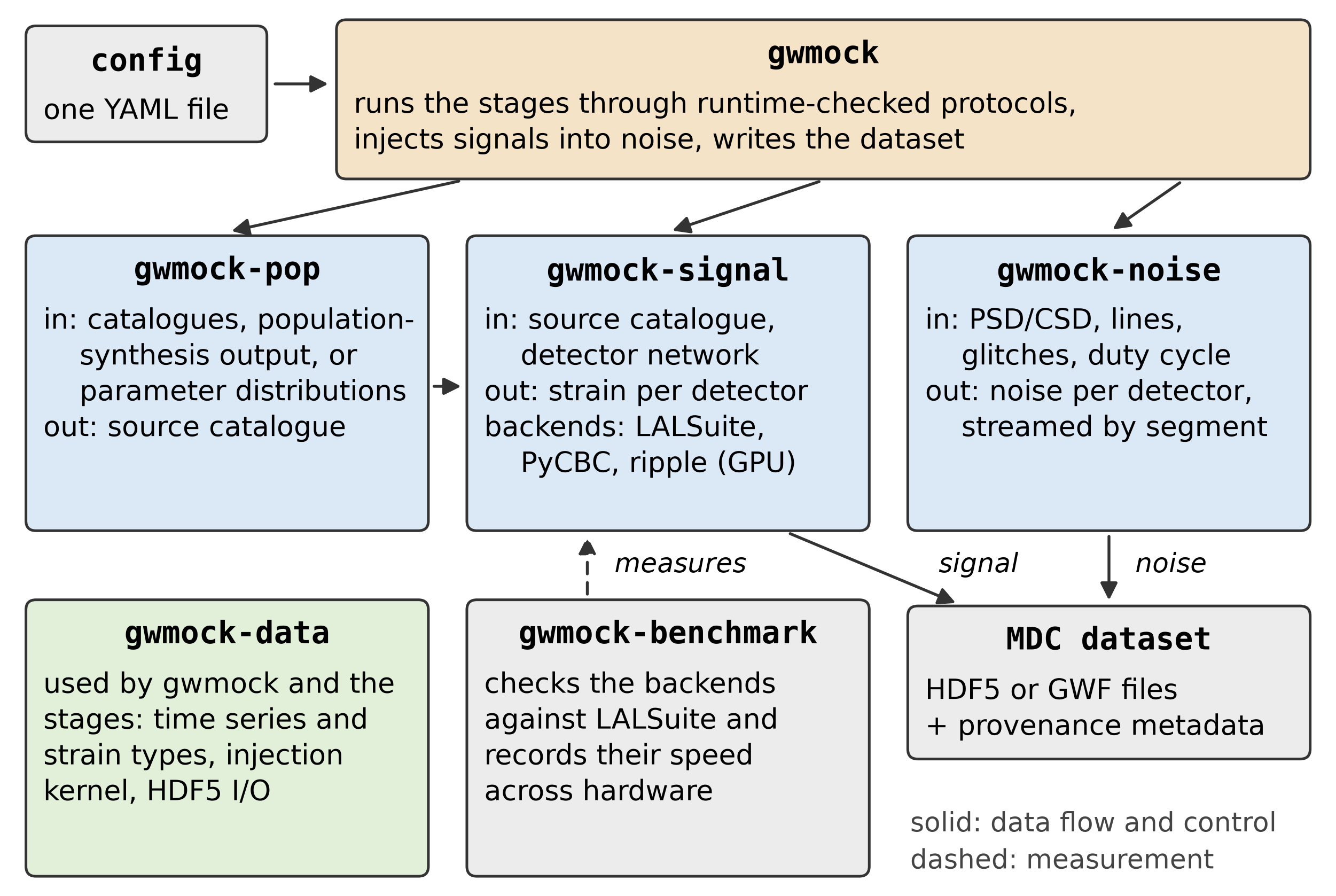}}
\caption{The \texttt{gwmock} packages and how data flows between them. A
YAML configuration drives \texttt{gwmock}, which runs the population,
signal, and noise stages, injects the signals into the noise, and writes
the dataset. Each box lists the stage's inputs and outputs.
\texttt{gwmock}, \texttt{gwmock-pop}, \texttt{gwmock-signal}, and
\texttt{gwmock-noise} depend on \texttt{gwmock-data};
\texttt{gwmock-benchmark} measures the \texttt{gwmock-signal}
backends.\label{fig:architecture}}
\end{figure}

The ecosystem is layered (\autoref{fig:architecture}): the stages do not
require one another, interact only through public interfaces (typed
protocols that any implementation can satisfy), and share one data
layer, so components can be replaced independently.

\begin{itemize}
\tightlist
\item
  \textbf{\texttt{gwmock-data}} holds the types the stages exchange ---
  a uniformly sampled time series whose samples may be NumPy or JAX
  arrays (and stay on the GPU), multi-detector strain stacks, and
  sampling grids --- together with the band-limited resampling kernel
  used to place and inject signals at sub-sample offsets, and
  GWpy-compatible HDF5 input and output that needs neither h5py nor
  GWpy. It was extracted from code previously duplicated across the
  stages, so each shared operation is defined once and the packages
  agree on it by construction; the trade-off is a common dependency that
  every stage must track.
\item
  \textbf{\texttt{gwmock-pop}} can build a population in four ways.
  Catalogue loaders read comma-separated values (CSV) or HDF5 population
  files from a local path, or fetch and cache them from web servers,
  Amazon S3 storage, or Zenodo, mapping columns to canonical parameters
  and recording each file's checksum for provenance. Published
  population products, such as the Einstein Telescope design-comparison
  catalogues and those of Dupletsa et al.
  (\citeproc{ref-2607.27311}{2026}), are pinned by checksum and drawn
  with a seeded Poisson count per source class. A synthesis module turns
  population-synthesis runs, such as those of \texttt{SEVN}
  (\citeproc{ref-2211.11774}{Iorio et al., 2023}), into merger-rate
  densities and catalogues using the convolution of \texttt{cosmoRate}
  (\citeproc{ref-2004.09533}{Santoliquido et al., 2020},
  \citeproc{ref-2009.03911}{2021}). These three yield realistic
  populations. For controlled studies, a \texttt{GraphSimulator}
  compiles a declarative parameter graph into a topologically ordered
  sampling pipeline executed with JAX, alongside ready-made simulators
  for binary black holes, binary neutron stars, and neutron star--black
  hole binaries, plus mixture and Poisson-rate composition. The design
  trade-off for the sampler is a declarative graph over free-form
  Python: it costs some expressiveness but buys validation without
  execution, serialisable provenance, and reproducibility.
\item
  \textbf{\texttt{gwmock-signal}} defines a stable simulator boundary
  (\texttt{GWSimulator}) that returns per-detector strain, and a backend
  abstraction over \texttt{LALSuite}/\texttt{PyCBC}/\texttt{ripple}. Its
  central trade-off is a serial, full-coverage oracle on the central
  processing unit (CPU) versus a GPU-batched path covering fewer
  waveform models: the batched simulator generates many events on a
  shared frequency grid via \texttt{jax.vmap} and projects them with a
  JAX-native antenna response, while the CPU backend remains the
  correctness reference. Beyond compact binaries, it simulates burst,
  continuous-wave, and stochastic-background signals, and its detector
  projection includes Earth rotation, finite-arm response, and
  solar-system time delays, which matter for the long-duration signals
  seen by next-generation detectors.
\item
  \textbf{\texttt{gwmock-noise}} synthesises detector noise --- colored
  and correlated Gaussian noise drawn from power and cross spectral
  densities (PSDs and CSDs), spectral lines, Schumann-resonance
  correlated magnetic noise, non-stationary noise from time-varying
  PSDs, real detector noise retrieved from the Gravitational Wave Open
  Science Center (GWOSC) (\citeproc{ref-2302.03676}{LIGO Scientific
  Collaboration, Virgo Collaboration and KAGRA Collaboration, 2023}),
  and transient glitches, including \emph{blip} glitches generated by a
  generative adversarial network via \texttt{gengli}
  (\citeproc{ref-2203.06494}{Lopez et al., 2022}) and real-life glitches
  based on data from the third LIGO--Virgo--KAGRA observing run (O3)
  obtained via \texttt{DeepExtractor} (\citeproc{ref-2501.18423}{Dooney
  et al., 2025}) --- and ships Einstein Telescope noise-curve presets. A
  duty-cycle model of lock losses and scheduled maintenance interrupts
  the data stream the way real observing runs do. It exposes a streaming
  interface that continues noise statefully across segment boundaries;
  the trade-off is that stateful streaming complicates naive
  parallelisation but is what lets long, contiguous MDC runs avoid
  discontinuities at chunk edges.
\item
  \textbf{\texttt{gwmock}} binds the stages through adapters that
  satisfy runtime-checkable protocols (\texttt{GWPopSimulator},
  \texttt{GWSimulator}, \texttt{NoiseSimulator}), resolving backends
  from built-in aliases, entry points, or \texttt{module:Class} strings.
  The trade-off --- runtime protocol checking over static typing ---
  admits duck-typed third-party backends at the cost of deferring some
  errors to load time. It writes HDF5 or GWF output with embedded
  provenance metadata and detector state vectors from the duty-cycle
  model, generates Slurm and HTCondor jobs for cluster-scale campaigns,
  and publishes finished datasets to Zenodo.
\item
  \textbf{\texttt{gwmock-benchmark}} keeps benchmark tooling, results,
  and figures out of the scientific packages. Contributors submit tiny,
  metrics-only JSON records with full hardware/version provenance; a
  docs pipeline regenerates all figures and tables, and the dataset is
  republished as a versioned, static JSON data application programming
  interface (API).
\end{itemize}

\section{Research impact statement}\label{research-impact-statement}

The ecosystem's near-term significance rests on concrete, reproducible
evidence rather than adoption claims. Its accelerated, GPU-batched
generation path is held to the \texttt{LALSuite} reference by a recorded
consistency suite, keeping catalogue-scale MDC generation trustworthy
enough to build analyses on. Rather than freezing such numbers into this
paper, \texttt{gwmock-benchmark} provides a public platform that records
consistency and performance results across backends, hardware, and
package versions and republishes them as a versioned static data API, so
they remain independently verifiable and reproducible over time. The
packages are released on PyPI with archival DOIs on Zenodo, documented
user guides, and continuous integration, and are positioned as general
simulation infrastructure for mock data challenges, with the Einstein
Telescope MDCs as their first application.

\section{Author contributions}\label{author-contributions}

I.C.F.W. designed and implemented the software, including functionality
beyond the requirements of the first Einstein Telescope mock data
challenge (MDC-1). F.C. contributed correlated-noise generation, binary
neutron star and neutron star--black hole populations, signal-to-noise
ratio computation, and fixes across the orchestrator and the stages.
R.C. implemented the \texttt{DeepExtractor} glitch model in
\texttt{gwmock-noise}. H.S. helped coordinate the continuous-wave
component of the Einstein Telescope MDC, guiding the continuous-wave
support in \texttt{gwmock}; H.S. also documented continuous-wave signal
generation in \texttt{gwmock-signal} and contributed performance results
to \texttt{gwmock-benchmark}. J.J. defined the components
\texttt{gwmock} had to provide for MDC-1.

\section{AI usage disclosure}\label{ai-usage-disclosure}

Generative AI tools were used in developing the software and in
preparing this paper: the agentic coding assistants Claude Code
(Anthropic; version 2.1.330) with Claude Opus 5.5 models, and Codex
(OpenAI; codex-cli version 0.171.0) with GPT-6.1 Sol models. The tools
were updated continuously during development (2025--2026); the versions
given are those current at submission. Across the six packages they were
used for code generation, refactoring, test scaffolding, and
documentation; for this paper they were used for editorial review and
revision: suggesting wording, structure, and cuts, and checking
references against their sources. All AI-assisted contributions were
reviewed by the authors and verified through the project's own
safeguards: unit tests enforced on every pull request through GitHub
Actions, property-based tests for sampling contracts, slower end-to-end
tests that validate complete generation workflows, and --- for the
accelerated waveform path --- quantitative consistency checks against
the \texttt{LALSuite} reference implementation maintained in
\texttt{gwmock-benchmark}. Architectural decisions, the protocol design,
the scientific validation strategy, and the claims made in this paper
are the authors' own.

\section{Acknowledgements}\label{acknowledgements}

We thank the chairs of the Einstein Telescope Data Analysis Platform
division (Division 10), Filippo Santoliquido, Anuradha Samajdar, and
Tito Dal Canton, for motivating this work, and Sumit Kumar, Luca Negri,
and Harsh Narola for early contributions to glitch prototyping and
population input and output. We thank Chris Van Den Broeck, Tjonnie Li,
Soumen Roy, and Milan Wils for discussions of the features this work
requires. We thank the Einstein Telescope Collaboration's internal
reviewer for a careful reading of the manuscript and comments that
improved it. We acknowledge the developers of \texttt{LALSuite}
(\citeproc{ref-lalsuite}{LIGO Scientific Collaboration, Virgo
Collaboration and KAGRA Collaboration, 2018}), \texttt{PyCBC}
(\citeproc{ref-1508.02357}{Usman et al., 2016}), \texttt{GWpy}
(\citeproc{ref-10.1016ux2fj.softx.2021.100657}{Macleod et al., 2021}),
\texttt{ripple} (\citeproc{ref-2302.05329}{Edwards et al., 2024}),
\texttt{JAX} (\citeproc{ref-jax}{Bradbury et al., 2018}), and
\texttt{gengli} (\citeproc{ref-2203.06494}{Lopez et al., 2022}), on
which this ecosystem builds.

I.C.F.W. and F.C. are supported by the Research Foundation Flanders
(FWO) research project G086722N and FWO International Research
Infrastructure (IRI) projects I002123N and I000725N. R.C. is supported
by the Royal Observatory of Belgium, Fonds Wetenschappelijk Onderzoek
(FWO) research project G0A5E24N, and FWO International Research
Infrastructure (IRI) project I000725N. J.J. acknowledges support from
the Fonds de la Recherche Scientifique (FNRS) and the Royal Observatory
of Belgium.

\section*{References}\label{references}
\addcontentsline{toc}{section}{References}

\protect\phantomsection\label{refs}

\end{document}